\documentclass[sigconf, nonacm]{acmart}

\usepackage{pvldb}

\renewcommand\vldbdoi{XX.XX/XXX.XX}
\renewcommand\vldbpages{XXX-XXX}
\renewcommand\vldbavailabilityurl{https://github.com/KejingLu-810/CoSearch}

\usepackage[ruled,vlined,noend]{algorithm2e}
\DontPrintSemicolon
\SetAlgoVlined
\SetAlgoNoEnd
\SetKwInput{KwIn}{Input}
\SetKwInput{KwOut}{Output}
\SetKw{KwRet}{return}
\usepackage{enumitem}
\usepackage{mathtools}
\usepackage{placeins}
\usepackage{dblfloatfix}
\usepackage{tikz}
\usetikzlibrary{arrows.meta}

\newcommand{\vx}{\mathbf{x}}
\newcommand{\vq}{\mathbf{q}}
\newcommand{\vu}{\mathbf{u}}
\renewcommand{\vv}{\mathbf{v}}
\newcommand{\vr}{\mathbf{r}}
\newcommand{\vo}{\mathbf{o}}
\newcommand{\vz}{\mathbf{z}}
\newcommand{\vone}{\mathbf{1}}
\newcommand{\R}{\mathbb{R}}
\newcommand{\E}{\mathbb{E}}
\newcommand{\Var}{\operatorname{Var}}
\newcommand{\Cov}{\operatorname{Cov}}
\newcommand{\ip}[2]{\langle #1,#2\rangle}
\newcommand{\dist}{\delta}
\newcommand{\est}{\widehat{\dist}}

\newtheorem{mctheorem}{Theorem}
\newtheorem{mccorollary}{Corollary}

\title[CoSearch: Cooperative Estimation across Memory and SSD for Graph-Based Vector Search]{CoSearch: Cooperative Estimation across Memory and SSD\texorpdfstring{\\}{ }for Graph-Based Vector Search}
\author{Kejing Lu}
\affiliation[obeypunctuation=true]{\institution{University of Yamanashi}, \city{Kofu}, \country{Japan}}
\email{lu@db.is.i.nagoya-u.ac.jp}

\author{Zhenpeng Pan}
\affiliation[obeypunctuation=true]{\institution{Beijing Institute of Technology}, \city{Zhuhai}, \country{China}}
\email{ispan.zhenpeng@bit.edu.cn}

\author{Yoshiharu Ishikawa}
\affiliation[obeypunctuation=true]{\institution{Nagoya University}, \city{Nagoya}, \country{Japan}}
\email{ishikawa@i.nagoya-u.ac.jp}

\author{Chuan Xiao}
\affiliation[obeypunctuation=true]{\institution{Osaka University}, \city{Osaka}, \country{Japan}}
\email{chuanx@ist.osaka-u.ac.jp}

\author{Ye Yuan}
\affiliation[obeypunctuation=true]{\institution{Beijing Institute of Technology}, \city{Beijing}, \country{China}}
\email{yuan-ye@bit.edu.cn}

\author{Jianbin Qin}
\authornote{Corresponding author.}
\affiliation[obeypunctuation=true]{\institution{Shenzhen University}, \city{Shenzhen}, \country{China}}
\email{qinjianbin@szu.edu.cn}

\begin{abstract}
SSD-based graph search uses compact in-memory codes to select vector records for retrieval, but longer codes improve routing at the cost of collection-wide memory. We present CoSearch, which combines estimates from point codes in memory and edge codes stored with parent SSD records. CoSearch builds on CoEst, a unified unbiased inner-product estimator with variance and probability bounds that guide codebook design and fusion. As edge information arrives from multiple parents, CoSearch incrementally refines candidate priorities before issuing SSD reads. Independently adjustable point and edge budgets let SSD information compensate for short or absent point codes. With no point codes, CoSearch achieves about twice the geometric-mean QPS of PipeANN at 95\% recall for top-100 search while using 60--88\% less peak search memory. At matched standard point-code budgets, it performs 15--74\% fewer random I/Os than PipeANN.
Our code is available at \url{https://github.com/KejingLu-810/CoSearch}.
\end{abstract}

\AddToHook{para/begin}{\looseness=-1}

\begin{document}
\maketitle

\pagestyle{plain}

\section{Introduction}
\label{sec:intro}

Approximate nearest neighbor search (ANNS) finds the data vectors most similar to a query without comparing the query with every vector in a dataset. In recent years, it has become a fundamental operation in modern data systems and supports applications such as semantic search, recommendation, and retrieval augmented generation. Graph indexes are among the most widely used approaches to ANNS because they provide a favorable tradeoff between search accuracy and query latency. These advantages have led many mainstream vector database systems to adopt graph indexes as a core component of their vector search engines.

We first briefly review how graph indexes are constructed and searched. During construction, each data vector is represented by a node connected to a small set of carefully selected neighbors, forming a sparse proximity graph. During search, the system starts from one or more entry nodes and repeatedly expands the most promising unexpanded candidate. Its neighbors are evaluated and considered for further exploration. By visiting only a small part of the graph, the search can achieve high recall while examining far fewer vectors than exhaustive search.

For large or high-dimensional datasets, keeping both the graph and full vectors in memory can be impractical. To tackle this issue, graph indexes reduce this memory demand by storing node records on SSDs. However, fetching a candidate's vector whenever its distance is evaluated would incur many random I/Os. SSD graph search methods such as DiskANN and PipeANN therefore retain compact vector codes, typically product quantization (PQ) codes~\cite{pq}, for all points in memory~\cite{diskann,pipeann}. These codes estimate candidate distances before SSD reads are issued, helping the search select promising candidates and reduce unnecessary random I/Os.

Although compact codes substantially reduce memory use, storing one code for every point still requires memory proportional to the dataset size. In the configurations evaluated in this paper, these codes occupy approximately 0.5\%--8\% of the space required by the full vectors. Their combined memory footprint therefore remains substantial at large scale. Shortening the codes saves memory but can increase distance estimation errors. These errors can misorder candidates and cause unnecessary SSD reads, reducing search efficiency at a given recall. This tradeoff raises a question. \emph{Can SSD graph search further reduce, or even eliminate, its dependence on codes stored in memory while matching or surpassing the search efficiency of existing systems at the same recall?}

We address this question with CoSearch, an SSD graph search method that combines distance estimates from memory and SSD. CoSearch uses two kinds of compact codes. An optional \emph{point code} stored in memory provides a \emph{point estimate} of a data vector's distance to the query. For each directed edge, an \emph{edge code} is stored in the SSD node record of its source node, which we call the parent. Reading this SSD node record provides the parent vector and edge codes needed to compute \emph{edge estimates} for its neighbors before their own SSD node records are fetched. When the same candidate is reached through several parents, each parent can provide another edge estimate. CoSearch combines the available point and edge estimates before deciding whether to read the candidate. Independent budgets for point and edge codes let SSD information compensate for shorter point codes.

To combine point and edge estimates effectively, we need a common way
to quantify their errors. We study this problem through inner product
estimation because both cosine and $\ell_2$ distances can be computed
from inner products and vector norms. Once the required norms are known, the inner product is the remaining quantity to estimate. However, point and edge codes represent different vectors and may introduce different biases and variances. To account for these differences, we introduce CoEst, a unified inner product estimator for compact vector representations. CoEst first applies the same random orthogonal transform to the query and the vector being encoded. It then uses moments of the decoded representation to correct estimation bias and quantify estimation error. We prove that this calibration yields an unbiased estimator and derive explicit variance formulas and probability bounds. The variance formulas provide a basis for weighting point and edge estimates when combining them in CoSearch. The analysis also guides shared codebook selection to reduce mean estimation error.

During graph traversal, however, an additional edge estimate can
influence a candidate's read decision only before its SSD read is
submitted. CoSearch therefore maintains a frontier that orders
candidates by their current fused scores. As further edge estimates
are incorporated, CoSearch updates the candidate's score and its
position in the frontier, allowing the new estimates to change the
order of future reads. If a candidate leaves the frontier before its
read is submitted, CoSearch retains its accumulated estimates.
A later edge estimate can therefore improve its score and bring it
back into the frontier. This refinement continues until the candidate's
read request is submitted, at which point its fused score is fixed.
CoSearch performs these updates alongside concurrent SSD reads and
submits each candidate at most once.

Our contributions in this paper are as follows.
\begin{itemize}[leftmargin=*]
  \item We introduce CoEst, a unified inner product estimator,
  and establish its unbiasedness, variance formulas, and probability
  bounds for compact representations. These results relate estimation
  error to the representation's alignment and norm moments, allowing
  different coding rules to be compared within the same analysis.
  They also yield a codebook selection objective that targets average
  estimation error and provide variance information for weighting
  estimates according to their reliability.

  \item We develop CoSearch, an SSD graph search method with independently
  adjustable budgets for point and edge codes. By deriving compatible distance
  estimates from these representations, CoSearch allows information
  stored on SSD to compensate for shorter point codes in memory.
  This design supports search without a point table and allows
  the same graph topology to serve different memory budgets through
  changes to its associated codes, exposing a tradeoff between SSD
  space and the memory required to store point codes.

  \item We design a search procedure that integrates fusion from multiple
  parents with candidate ordering before SSD read submission. Later
  estimates can therefore change future read decisions and return
  promising candidates to the frontier after they have been displaced.
  Two accumulated sums support constant time fusion updates with constant
  space per candidate. This keeps refinement inexpensive as estimates
  accumulate and allows it to proceed alongside concurrent SSD reads.

\item We evaluate CoSearch on four datasets containing 100 million to
one billion vectors with dimensions from 96 to 1536. Without point
codes, CoSearch delivers about twice the geometric-mean throughput of PipeANN
at 95\% recall for top-100 search and reduces peak search RSS by 60--88\%.
At matched standard point-code budgets, CoSearch performs 15--74\% fewer random I/Os than PipeANN.
\end{itemize}

\section{Unified Inner Product Estimation}
\label{sec:moment}

In this section, given vectors $\vq,\vv\in\R^d$, we seek an accurate estimate of their
inner product $\ip{\vq}{\vv}=\vq^\top\vv$ using compact vector
representations. We first construct CoEst, a unified inner product estimator,
and characterize its variance and probability bounds. We then study how several estimates
of the same inner product can be combined, including the case in which their
errors are correlated. Finally, we use the resulting error characterization
to construct and select shared codebooks for blocks of the same dimension. Complete proofs are provided in the technical appendix~\cite{cosearch-appendix}.

\subsection{A General Inner-Product Estimator}
\label{sec:calibration}

We keep $\vq$ uncompressed and use a compact code to represent the transformed
direction of $\vv$.
For nonzero $\vv$, draw $H$ from the uniform (Haar) distribution on
$O(d)$, apply it to both vectors, and define
$\mathbf{s}=H\vv/\|\vv\|$. Orthogonality gives
$\ip{H\vq}{H\vv}=\ip{\vq}{\vv}$, while the random orthogonal transform makes
$\mathbf{s}$ uniform on $\mathbb S^{d-1}\subset\R^d$. Let
$g(\mathbf{s})\in\R^d$ be its decoded representation, including any
normalization and scalar multiplier applied during decoding.
Unless otherwise specified, moments and unconditional probabilities are taken over $H$.
To calibrate the decoded representation, we define its mean
alignment as $\mu=\E\ip{\mathbf{s}}{g(\mathbf{s})}$. When $\mu>0$ and
$\E\|g(\mathbf{s})\|^2<\infty$, we define CoEst by
\begin{equation}
 \mathcal K_g(\vq,\vv)
 =\frac{\|\vv\|}{\mu}\ip{H\vq}{g(H\vv/\|\vv\|)}.
 \label{eq:general-kernel}
\end{equation}
When either vector is zero, we define CoEst to be zero with zero variance. Then, we characterize CoEst through two additional moments. For a uniform direction $\mathbf{s}$, let $M_2=\E\|g(\mathbf{s})\|^2$ and $\mu_2=\E\ip{\mathbf{s}}{g(\mathbf{s})}^2$. For $d>1$, define
$a=\mu_2/\mu^2-1$ and $b=(M_2-\mu_2)/(\mu^2(d-1))$. These moments characterize CoEst as follows.

\begin{mctheorem}[Unbiasedness and variance]
\label{thm:moments}
For $d>1$ and fixed vectors $\vq$ and $\vv$ chosen independently of $H$, the estimator
in Equation~\eqref{eq:general-kernel} satisfies
$\E\mathcal K_g(\vq,\vv)=\ip{\vq}{\vv}$ and $a,b\ge0$. Its variance is
\begin{equation}
 \Var\mathcal K_g(\vq,\vv)
 =b\|\vq\|^2\|\vv\|^2
 +(a-b)\ip{\vq}{\vv}^2.
 \label{eq:variance}
\end{equation}
\end{mctheorem}

The variance formula gives the average squared error over the random
orthogonal transform. We next condition on the transformed direction to separate
alignment variation from
perpendicular fluctuation. For $\vv\ne\mathbf 0$, write
$\theta=\ip{\vq}{\vv}$ and
$\vq_r=\vq-\theta\vv/\|\vv\|^2$. For
$\mathbf{s}=H\vv/\|\vv\|$, define
$L=\ip{\mathbf{s}}{g(\mathbf{s})}$ and
$T=\|g(\mathbf{s})-L\mathbf{s}\|$. Conditional on $\mathbf{s}$, the representation is fixed, while the
direction of $H\vq_r$ remains uniform in the subspace perpendicular to
$\mathbf{s}$. Concentration on the unit sphere of this subspace therefore
controls the conditional estimation error. For any $0<\epsilon<1$, we
define the corresponding conditional error radius
$R_\epsilon(\mathbf{s})$ as follows:

\begin{equation}
 R_\epsilon(\mathbf{s})=
 \frac{\|\vv\|\|\vq_r\|T}{\mu}
 \sqrt{\frac{2\log(2/\epsilon)}{d-1}}.
 \label{eq:conditional-radius}
\end{equation}

With this radius, the following theorem characterizes the conditional mean and bounds the deviation around it.

\begin{mctheorem}[Conditional probability bound]
\label{thm:concentration}
For fixed $\vq,\vv\in\R^d$ with $d>1$ and $\vv\ne\mathbf 0$, the conditional mean is
$\E[\mathcal K_g\mid\mathbf{s}]=\theta L/\mu$. Moreover, we have
\begin{equation}
 \Pr\!\left[
 \left|\mathcal K_g-\frac{\theta L}{\mu}\right|
 >R_\epsilon(\mathbf{s})\,\middle|\,\mathbf{s}
 \right]\le\epsilon.
 \label{eq:conditional-tail}
\end{equation}
Consequently, the conditional absolute error is at most
$R_\epsilon(\mathbf{s})+|\theta||L-\mu|/\mu$ with probability at least
$1-\epsilon$.
\end{mctheorem}

In Theorem~\ref{thm:concentration}, the term
$|\theta||L-\mu|/\mu$ accounts for variation in $L$, while
$R_\epsilon(\mathbf{s})$ accounts for perpendicular fluctuation through
$T$. To bound both without conditioning on $\mathbf{s}$, let
$T_{\max}$ bound $T$ uniformly over $\mathbf{s}$, and let $\sigma^2\ge0$
satisfy $\E e^{\lambda(L-\mu)}\le e^{\lambda^2\sigma^2/2}$ for every
$\lambda\in\R$. Using these bounds, we define $\overline V_g$ as follows.
\begin{equation}
 \overline V_g=
 \frac{\sigma^2\theta^2}{\mu^2}
 +\frac{T_{\max}^2}{\mu^2(d-1)}
 \bigl(\|\vq\|^2\|\vv\|^2-\theta^2\bigr).
 \label{eq:kernel-proxy}
\end{equation}
The following corollary gives the unconditional error bound.

\begin{mccorollary}[Unconditional probability bound]
\label{cor:uniform-tail}
Under the preceding conditions, $\overline V_g$ gives the following
concentration bound for the centered estimation error. For every
$0<\epsilon<1$,
\begin{equation}
 \Pr\left[|\mathcal K_g-\theta|>
 \sqrt{2\overline V_g\log(2/\epsilon)}\right]\le\epsilon.
 \label{eq:kernel-tail}
\end{equation}
\end{mccorollary}

The preceding results give probability bounds for a fixed vector pair.
The same moment characterization also gives the average squared error of
any fixed representation map $g$. For a fixed unit vector $\vv$ and an
independent uniform unit query $\vq$, we define this average error $\mathcal R(g)$ as follows.
\begin{equation}
 \mathcal R(g)=\E_{H,\vq}\!\left[
 \left(\mathcal K_g(\vq,\vv)-\ip{\vq}{\vv}\right)^2\right]
 =\frac{M_2/\mu^2-1}{d}.
 \label{eq:codebook-risk}
\end{equation}

Equation~\eqref{eq:codebook-risk} also determines the magnitude assigned
to a selected direction. Let $\vz(\mathbf{s})$ be a selected unit
direction and write
$A(\mathbf{s})=\ip{\mathbf{s}}{\vz(\mathbf{s})}$. For a representation
$g_f(\mathbf{s})=f(\mathbf{s})\vz(\mathbf{s})$ with
$\E[f(\mathbf{s})^2]<\infty$ and
$\E[f(\mathbf{s})A(\mathbf{s})]>0$, we have
$\mu=\E[f(\mathbf{s})A(\mathbf{s})]$ and
$M_2=\E[f(\mathbf{s})^2]$. Let
$\nu=\E[A(\mathbf{s})^2]$. Substituting these moments into
Equation~\eqref{eq:codebook-risk} and applying the Cauchy--Schwarz
inequality gives
\begin{equation}
 \mathcal R(g_f)
 =\frac{1}{d}\left(
 \frac{\E[f(\mathbf{s})^2]}
 {\E[f(\mathbf{s})A(\mathbf{s})]^2}-1\right)
 \ge\frac{1}{d}\left(\frac{1}{\nu}-1\right).
 \label{eq:optimal-scaling-risk}
\end{equation}
Equality holds when
$f(\mathbf{s})=cA(\mathbf{s})$ with probability one for some positive
constant $c$. The constant is removed by the calibration in
Equation~\eqref{eq:general-kernel}, so we use
$f(\mathbf{s})=A(\mathbf{s})$. Thus, once the direction is selected,
multiplying it by its alignment minimizes the average squared estimation
error within this family. Section~\ref{sec:codebook} applies this result
to the equal-norm rule using shared codebooks.


\subsection{Fusion of Unbiased Estimates}
\label{sec:fusion}

Section~\ref{sec:calibration} characterizes the accuracy of CoEst.
We now determine how multiple estimates of the same inner product can be
combined. Let $D=(D_1,\ldots,D_m)^\top$ satisfy
$\E D=\theta\vone$, where $\theta=\ip{\vq}{\vv}$ and $\vone\in\R^m$ is the vector of ones. Let
$\Sigma=\Cov(D)$. For deterministic weights $\mathbf w$, the linear estimate $\mathbf w^\top D$ is unbiased
under the constraint $\vone^\top\mathbf w=1$ and has variance
$\mathbf w^\top\Sigma\mathbf w$. We choose $\mathbf w$ to minimize this variance.
When $\Sigma$ is positive definite, the classical solution~\cite{aitken}
gives the optimal weight vector $\mathbf w_*$ and the variance
$\Var(\mathbf w_*^\top D)$ of the resulting estimate as follows.
\begin{equation}
 \mathbf w_*=
 \frac{\Sigma^{-1}\vone}{\vone^\top\Sigma^{-1}\vone},
 \qquad
 \Var(\mathbf w_*^\top D)=
 \frac{1}{\vone^\top\Sigma^{-1}\vone}.
 \label{eq:correlated-fusion}
\end{equation}
Suppose the estimation errors $D_i-\theta$ are mutually uncorrelated.
Then their covariance matrix is
$\Sigma=\operatorname{diag}(V_1,\ldots,V_m)$ with
$V_i=\Var(D_i)>0$. Substituting this covariance matrix into
Equation~\eqref{eq:correlated-fusion} yields the inverse variance weighted estimate $\widehat\theta_f$ as follows.
\begin{equation}
 \widehat\theta_f=
 \frac{\sum_{i=1}^m D_i/V_i}
      {\sum_{i=1}^m 1/V_i}.
 \label{eq:diagonal-fusion}
\end{equation}
Equation~\eqref{eq:diagonal-fusion} also admits an incremental form.
This form applies when estimates of the same inner product become available
sequentially, as described in Section~\ref{sec:candidate-state}.
Set $S=P=0$ initially. When an estimate $D_i$
becomes available, update
$S\leftarrow S+D_i/V_i$ and $P\leftarrow P+1/V_i$.
After at least one estimate has been incorporated, the fused estimate is \(\widehat\theta_f=S/P\). Its variance is \(1/P\) when the weights are fixed and the estimation errors are uncorrelated.

The incremental update requires the variance $V_i$ of each estimate $D_i$. However, Equation~\eqref{eq:variance} depends on the unknown inner product being estimated, so $V_i$ cannot be evaluated directly. During search, we therefore use estimated variances in place of the exact variances assumed in the analysis above.

\subsection{Shared Codebooks for Estimation}
\label{sec:codebook}

To instantiate the representation map $g$, partition
$\mathbf{s}=H\vv/\|\vv\|$ into $B$ blocks. Let $\mathbf{s}_b$ denote
block $b$ and let $d_b$ denote its dimension, where
$\sum_{b=1}^B d_b=d$. Define
$\mathcal D=\{d_b:1\le b\le B\}$ as the set of distinct block dimensions,
and let $J\ge2$ be an even codebook size. Blocks of the same dimension
share one codebook. For each $d'\in\mathcal D$, let
$\bar C_{d'}=\{\bar{\mathbf c}_{d',1},\ldots,
\bar{\mathbf c}_{d',J}\}$ be a reference codebook containing $J/2$
nonzero codewords and their negatives. The reference codebooks are
generated offline and reused across datasets.

We use two codebook families, called equal-norm and variable-norm.
Equal-norm codebooks offer more efficient query evaluation, while
variable-norm codebooks can provide higher estimation accuracy for
blocks of small dimension. In the
equal-norm family, every reference codeword
$\bar{\mathbf c}_{d',j}$ has unit length. We set
$\mathbf c_{d',j}=\bar{\mathbf c}_{d',j}/\sqrt B$
so that the concatenation of $B$ selected codewords has unit length.
In the variable-norm family, the reference codewords may have different
lengths. We instead set
$\mathbf c_{d',j}=\bar{\mathbf c}_{d',j}/\sqrt d$
to match the coordinate scale of $\mathbf{s}$. For either family, let
$C_{d'}=\{\mathbf c_{d',1},\ldots,\mathbf c_{d',J}\}$ denote the
scaled codebook, and let
$C=\{C_{d'}:d'\in\mathcal D\}$ collect the scaled codebooks used by the
block partition. Each block is represented by the index of its nearest
codeword. The assignment and complete reconstruction are defined as follows.
\begin{align}
 j_b(\mathbf{s})
 &\in\operatorname*{arg\,min}_{1\le j\le J}
 \|\mathbf{s}_b-\mathbf c_{d_b,j}\|^2,
 \label{eq:shared-codebook-assignment}\\
 Z_C(\mathbf{s})
 &=(\mathbf c_{d_1,j_1(\mathbf{s})},\ldots,
 \mathbf c_{d_B,j_B(\mathbf{s})}).
 \label{eq:shared-codebook-reconstruction}
\end{align}

To connect the reconstruction above to CoEst, define its
unit direction as
$\vz_C(\mathbf{s})=Z_C(\mathbf{s})/\|Z_C(\mathbf{s})\|$
and its alignment with $\mathbf{s}$ as
$A_C(\mathbf{s})=\ip{\mathbf{s}}{\vz_C(\mathbf{s})}$.
Let $\mu_C=\E[A_C]$ and $\nu_C=\E[A_C^2]$. The variable-norm rule uses
$g(\mathbf{s})=\vz_C(\mathbf{s})$. It normalizes the complete
reconstruction once and therefore preserves the relative lengths of the
selected block codewords. This rule has
$(\mu,\mu_2,M_2)=(\mu_C,\nu_C,1)$.
Before codeword quantization, the equal-norm reconstruction $Z_C(\mathbf{s})$ already has unit length.
The equal-norm rule uses
$g(\mathbf{s})=A_C(\mathbf{s})\vz_C(\mathbf{s})$
and has
$(\mu,\mu_2,M_2)=(\nu_C,\E[A_C^4],\nu_C)$.
Substituting these moments into Equation~\eqref{eq:codebook-risk} gives
\begin{align}
 \mathcal R(\vz_C)&=(\mu_C^{-2}-1)/d,
 \label{eq:variable-norm-risk}\\
 \mathcal R(A_C\vz_C)&=(\nu_C^{-1}-1)/d.
 \label{eq:equal-norm-risk}
\end{align}
The equal-norm rule uses the optimal alignment scaling for its selected directions.
The variable-norm rule can select different directions and saves scalar bytes by omitting the stored multiplier.
We therefore select between them under a common representation budget for
codes and scalar values. Notably, codebook selection also accounts for the finite precision of stored
codewords and multipliers. For both rules, we compute $\vz_C$ and $A_C$
after decoding and normalizing the complete reconstruction. We use these
decoded representations for both selection and moment calibration.
For the equal-norm rule, let $\widehat A_C$ denote the decoded alignment
multiplier. The corresponding moments are
$\mu=\E[\widehat A_CA_C]$, $M_2=\E[\widehat A_C^2]$, and
$\mu_2=\E[(\widehat A_CA_C)^2]$.
The risk is therefore determined by $M_2/\mu^2$, which reduces to
$1/\nu_C$ when $\widehat A_C=A_C$.

We next generate the codebook candidates that will be evaluated by these
objectives. Algorithm~\ref{alg:codebook-generation} constructs reusable
candidates for supported block dimensions up to 16. The equal-norm procedure
assigns uniform unit samples to their most aligned signed codewords and updates
each codeword to a leading unit eigenvector of the sum of outer products
of its assigned samples, as specified in the algorithm. The variable-norm
procedure assigns Gaussian samples to their nearest signed codewords and
updates each codeword to the sign aligned mean of its assigned samples.
Repeated initializations produce multiple candidates for both families.
For block dimensions above 16, we instead use equal-norm codebooks
formed by combining directions from randomly rotated cross-polytopes.

To choose the final representation from these candidates, we compare
codebooks together with block partitions under a fixed representation
budget. The block dimensions must sum to $d$, and the codes and scalar
values must fit this budget. For each candidate representation,
independent uniform validation directions estimate $M_2/\mu^2$.
Equation~\eqref{eq:codebook-risk} shows that minimizing this ratio is
equivalent to minimizing the average estimation error $\mathcal R(g)$,
so we retain the representation with the lowest estimated risk.
Once the codebooks and block partition are fixed, we use a separate
independent sample of uniform unit directions to estimate $\mu$,
$\mu_2$, and $M_2$ for the selected representation. These moments supply
the calibration constant in Equation~\eqref{eq:general-kernel} and the variance coefficients in Equation~\eqref{eq:variance}.

\begin{algorithm}[!t]
\small
\LinesNumbered
\SetArgSty{text}
\caption{Offline generation of shared codebooks}
\label{alg:codebook-generation}
\KwIn{Block dimension $d'\le16$, even codebook size $J$,\newline
and $n_{\mathrm{init}}$ initializations}
\KwOut{Equal-norm and variable-norm candidate codebooks}
Draw uniform unit samples in $\R^{d'}$\;
Draw standard Gaussian samples in $\R^{d'}$\;
\ForEach{initialization from $1$ to $n_{\mathrm{init}}$}{
  Initialize $J/2$ unit codewords from the unit samples\;
  \While{first iteration or unit assignments change}{
    Assign unit samples by largest absolute inner product\;
    \ForEach{codeword with assigned samples $\mathbf y$}{
      Update to a leading unit eigenvector of $\sum\mathbf y\mathbf y^\top$\;
    }
    Reset unassigned codewords with distinct unit samples having the smallest maximum absolute inner products\;
  }
  Save the equal-norm codewords and their negatives\;
  Initialize $J/2$ nonzero codewords from Gaussian samples\;
  \While{first iteration or assignments or signs change}{
    Assign samples to the nearest codeword or its negative\;
    \ForEach{codeword with assigned samples}{
      Reverse the signs of samples assigned to its negative\;
      Update the codeword to the mean of these samples\;
    }
    Reset unassigned codewords with distinct Gaussian samples farthest from their nearest codeword or negative\;
  }
  Save the variable-norm codewords and their negatives\;
}
\KwRet{all saved candidate codebooks}\;
\end{algorithm}

\subsection{Comparison with Quantization}
\label{sec:quantization-comparison}

CoEst expresses the unbiased estimators of RaBitQ~\cite{rabitq},
ExRaBitQ~\cite{exrabitq}, EDEN~\cite{eden}, and
BlockQuant~\cite{blockquant} through $g=\vz/A$, where $\vz$ is the
reconstructed unit direction and $A=\ip{\mathbf s}{\vz}$.
This form satisfies the moment conditions of Section~\ref{sec:calibration}
when $A>0$ with probability one and $\E[A^{-2}]<\infty$.
For RaBitQ, $A\ge1/\sqrt d$ ensures these conditions.
Theorem~\ref{thm:moments} therefore characterizes their variances
through the same moment formula. Different reconstruction rules
determine these moments, allowing their estimation errors to be
compared within a common analysis.
Our equal-norm rule multiplies by alignment through $g=A\vz$ and
uses shared moment calibration, giving $A\vz/\nu$ with $\nu=\E[A^2]$
before multiplier quantization.
This choice minimizes the mean squared error (MSE) under uniform unit
queries for the same direction rule, as established in
Equation~\eqref{eq:optimal-scaling-risk}.
Our variable-norm rule uses $g=\vz$ and mean alignment calibration,
saving the stored alignment multiplier under tighter representation
budgets.
We recover RaBitQ's probability bound (Theorem~3.2 in~\cite{rabitq})
by substituting $g=\vz/A$ into Theorem~\ref{thm:concentration}
and using $\mu=L=1$, $T^2=A^{-2}-1$, and
$\|\vq_r\|\le1$ for unit vectors.
Section~\ref{sec:estimator-accuracy} compares our point estimates with
ExRaBitQ, EDEN, BlockQuant, and TurboQuant under matching preprocessing
and total byte budgets.

\section{CoSearch: Cooperative Estimation for SSD Graph Search}
\label{sec:system}

Section~\ref{sec:moment} introduced CoEst, characterized its errors,
and derived a rule for fusing estimates of the
same target. Building on these results, we propose CoSearch, an SSD
graph search method that combines point estimates from memory with edge
estimates obtained after reading parent nodes. These estimates refine each
candidate's score before its SSD read is submitted. This section describes
code placement, distance estimation, screening, and fusion.
Section~\ref{sec:index} gives the construction and search algorithms.

\subsection{Overview of CoSearch}
\label{sec:overview}

Consider a dataset $X=\{\vx_1,\ldots,\vx_N\}\subset\R^d$ indexed by a directed proximity graph $G=(X,E)$ whose node records reside on SSD. CoSearch preserves the graph topology and augments each parent record with codes for its outgoing edges, while optionally retaining point codes in memory. For a query $\vq$, the available point and edge codes provide estimates of candidate distances, which CoSearch combines to order candidate SSD reads.

CoSearch supports three modes. Fused mode combines point and edge estimates and is the default. Point mode uses only point estimates and stores no edge codes. Edge mode uses only edge estimates and stores no point codes.


\begin{figure*}[!tb]
 \centering
 \includegraphics[width=\textwidth]{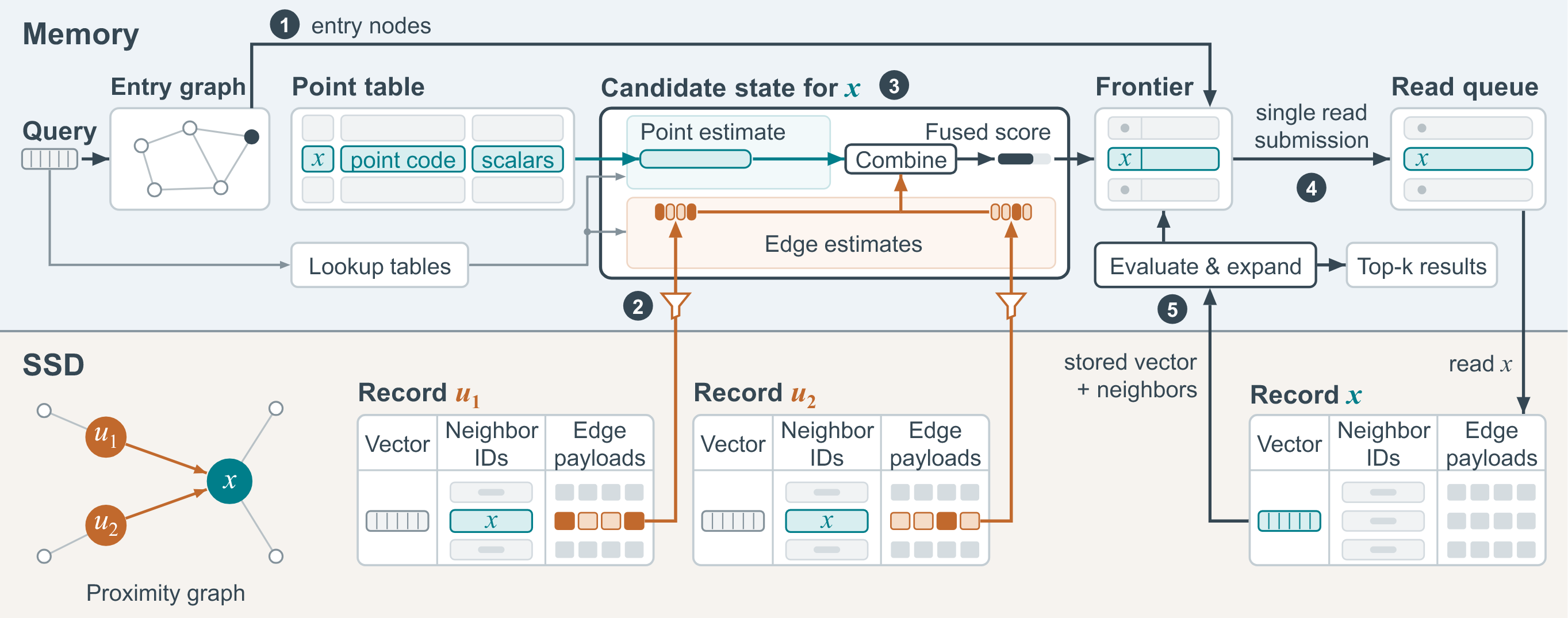}
 \Description{Memory contains the entry graph, point codes, candidate states,
 and read queue. SSD node records contain vectors, neighbor IDs, and edge
 payloads. Two parent reads supply estimates for the same candidate, whose
 fused score determines its read priority. The candidate is read once and
 its stored vector and neighbors are then processed.}
 \caption{CoSearch architecture. Memory holds the entry graph, point table,
 and candidate state. SSD node records store vectors, neighbor IDs, and edge
 payloads. (1) The entry graph supplies initial candidates. (2) Reading
 parents $u_1,u_2$ supplies edge estimates for candidate $x$.
 (3) The screened edge estimates are combined with the point estimate of $x$ to
 update its frontier priority. (4) Candidate $x$ is submitted for reading
 once. (5) Its fetched vector is scored and its neighbors are expanded.}
 \label{fig:architecture}
\Description{CoSearch stores point codes and candidate states in memory and edge codes with parent node records on SSD. Reading a parent supplies an edge estimate that can update a candidate before its own read is submitted.}
\end{figure*}

To make these estimates available at different stages of traversal,
CoSearch stores the point table in memory and edge payloads on SSD,
as illustrated in Figure~\ref{fig:architecture}. A small entry graph in memory supplies the initial candidates. When point codes are
stored, the point table contains one code and its scalar values for each
node, making its point estimate available upon discovery. The SSD node
record of a parent $\vu$ contains its vector, outgoing neighbor IDs, and
one edge payload for each $(\vu,\vx)\in E$. Reading this SSD node record
provides edge estimates for the neighbors before fetching their own records.

This placement allows CoSearch to allocate space independently to point and edge codes. Let $b_p$ denote the bytes used by each point code and its associated scalars in memory. For each directed edge, let $b_e$ and $b_s$ denote the bytes used by its code and associated scalars on SSD, respectively. These budgets determine the accuracy of the corresponding estimates. To account for differences in accuracy, CoSearch weights the estimates by their estimated variances.

\subsection{Point and Edge Estimates}
\label{sec:distance-estimates}

We independently sample the point and edge transforms $H_p$ and $H_e$
and hold them fixed throughout construction and search. They replace
$H$ in Equation~\eqref{eq:general-kernel} for their respective estimates.
Each use of $\mathcal K_g$ below takes the representation map and
calibration moments of the corresponding point or edge code.
The analysis in Section~\ref{sec:calibration} models these transforms by
the Haar distribution. The implementation uses structured orthogonal transforms and
recalibrates the representation moments for the selected codes.

For normalized cosine search, the routing score is
$1-\ip{\vq}{\vx}$. For $\ell_2$ search, dropping the query dependent
term $\|\vq\|^2/2$ leaves
$\|\vx\|^2/2-\ip{\vq}{\vx}$. We therefore define
$\delta_0(\vx)=1$ for cosine search and
$\delta_0(\vx)=\|\vx\|^2/2$ for $\ell_2$ search. Both point and edge
estimates target the routing score $\delta_0(\vx)-\ip{\vq}{\vx}$. We apply CoEst in Equation~\eqref{eq:general-kernel} using the representation map
$g$ selected for the point code in Section~\ref{sec:codebook}.
Under the variable-norm rule, the point code encodes $\vx$ directly, giving the inner product
estimate $\mathcal K_g(\vq,\vx)$. For this case, define
$\vq_o=\vq$ and $\vr_o=\vx$.
Under the equal-norm rule, let
$\vo=(\sum_{i=1}^N\vx_i)/\|\sum_{i=1}^N\vx_i\|$
denote the normalized dataset mean, using the first coordinate unit vector
when the mean is zero, and define
$\vq_o=\vq-\ip{\vo}{\vq}\vo$ and
$\vr_o=\vx-\ip{\vo}{\vx}\vo$.
The point code encodes $\vr_o$, while the scalar $\ip{\vo}{\vx}$ is
stored separately. Applying CoEst in Equation~\eqref{eq:general-kernel} to
$\vq_o$ and $\vr_o$ gives the inner product estimate
$\mathcal K_g(\vq_o,\vr_o)$.
We define the point estimate $\est_p$ for the two coding rules as follows.
\begin{equation}
 \est_p=
 \begin{cases}
  \delta_0(\vx)-\mathcal K_g(\vq,\vx),
    & \text{variable-norm rule},\\
  \delta_0(\vx)-\ip{\vo}{\vq}\ip{\vo}{\vx}
  -\mathcal K_g(\vq_o,\vr_o),
    & \text{equal-norm rule}.
 \end{cases}
 \label{eq:point-estimator}
\end{equation}

Once a parent node has been read, let $\vu\in X$ denote the corresponding
vector. The edge code on $(\vu,\vx)$ provides another estimate for
candidate $\vx$ by representing the difference
$\mathbf e_{u,x}=\vx-\vu$.
For a fixed candidate $\vx$, we omit $x$ from the subscripts of its
edge estimates, norm products, and fusion weights.
We apply CoEst in Equation~\eqref{eq:general-kernel} to $\vq$ and
$\mathbf e_{u,x}$ using the equal-norm rule of Section~\ref{sec:codebook}.
Since
$\ip{\vq}{\vx}=\ip{\vq}{\vu}+\ip{\vq}{\mathbf e_{u,x}}$,
we define the edge estimate $\est_{e,u}$:
\begin{equation}
 \est_{e,u}
 =\delta_0(\vx)-\ip{\vq}{\vu}
 -\mathcal K_g(\vq,\mathbf e_{u,x}).
 \label{eq:edge-estimator}
\end{equation}
To combine the point and edge estimates for a candidate $\vx$ using inverse
variance weighting, we estimate their variances. For the
$i$th point or edge estimate, let $\widehat K_i$ denote the inner product estimate used in
its computation. Specifically,
$\widehat K_i=\mathcal K_g(\vq_o,\vr_o)$ for a point estimate and
$\widehat K_i=\mathcal K_g(\vq,\mathbf e_{u,x})$ for an edge estimate.
Let $h_i$ denote the product of the two vector norms, with
$h_p^2=\|\vq_o\|^2\|\vr_o\|^2$ and
$h_{e,u}^2=\|\vq\|^2\|\mathbf e_{u,x}\|^2$.
The other terms in Equations~\eqref{eq:point-estimator}
and~\eqref{eq:edge-estimator} are known, so each point or edge estimate has the same
variance as its inner product estimate. Let $a^{(i)}$ and $b^{(i)}$ denote the
values of $a$ and $b$ defined in Section~\ref{sec:calibration}, calculated
from the moments of the coding rule used to produce the $i$th inner
product estimate.

With $a^{(i)}$, $b^{(i)}$, and $h_i$ specified,
Equation~\eqref{eq:variance} gives the variance of the $i$th point or
edge estimate as a function of the squared true inner product.
Since the true inner product is unknown before reading $\vx$, we
replace its square with $\widehat K_i^2$. The resulting approximation
to the variance of the $i$th estimate is
$b^{(i)}h_i^2+(a^{(i)}-b^{(i)})\widehat K_i^2$.
The Cauchy--Schwarz inequality bounds the squared true inner product
by $h_i^2$, whereas $\widehat K_i^2$ may exceed $h_i^2$. We therefore
use $\min\{\widehat K_i^2,h_i^2\}$ in place of $\widehat K_i^2$
when evaluating the variance approximation. The reciprocal of the
estimated variance serves as a fusion weight, so we also require
the estimated variance to be at least $V_{\min}>0$ to keep the
weight bounded. Combining the cap on the squared inner product
estimate with the lower bound on the variance, we define the
variance estimate $\widehat V_i$ as follows.
\begin{equation}
 \widehat V_i=\max\!\left\{V_{\min},
 b^{(i)}h_i^2+(a^{(i)}-b^{(i)})
 \min\{\widehat K_i^2,h_i^2\}\right\}.
 \label{eq:plugin}
\end{equation}

To use these variance estimates in the fusion rule of
Section~\ref{sec:fusion}, CoSearch applies a diagonal covariance
approximation with $\widehat V_i$ as the diagonal entries. 
The inverse variance rule then assigns the weight
$\omega_i=1/\widehat V_i$ to the $i$th point or edge estimate.
CoSearch uses these weights to combine the available point and edge
estimates into a fused score for each candidate.

\subsection{Candidate Fusion and Screening}
\label{sec:candidate-state}

Section~\ref{sec:distance-estimates} provides the point and edge estimates
and their fusion weights. We now specify which incoming edge estimates
contribute to a candidate's fused score. CoSearch maintains an ordered set
of at most $F$ candidates, called the frontier, where smaller scores have
higher priority. When the frontier is full, let $\tau$ denote its largest
score. This boundary provides a reference for screening incoming edge
estimates~\cite{peo}. While the frontier has room, we set $\tau=+\infty$
and incorporate edge estimates directly. Once it is full, the screening
test below determines whether each edge estimate enters fusion.

To apply this boundary to an edge $(\vu,\vx)$, we write the routing
score as
$\delta_0(\vx)-\ip{\vq}{\vu}-\ip{\vq}{\mathbf e_{u,x}}$.
For this score to be at most $\tau$, the edge inner product must satisfy
$\ip{\vq}{\mathbf e_{u,x}}\ge
\delta_0(\vx)-\ip{\vq}{\vu}-\tau$.
When $h_{e,u}=0$, the routing score is the known value $\delta_0(\vx)-\ip{\vq}{\vu}$, which we compare with $\tau$ directly.
For $h_{e,u}>0$, dividing the edge inner product by $h_{e,u}$ gives
the cosine between $\vq$ and $\mathbf e_{u,x}$. Dividing both sides
of the inequality by $h_{e,u}$ therefore gives the minimum cosine
needed to meet the score boundary, which we denote by
$\rho_0=(\delta_0(\vx)-\ip{\vq}{\vu}-\tau)/h_{e,u}$. Since a cosine lies in $[-1,1]$, the candidate's routing score must exceed $\tau$ when $\rho_0>1$, so we discard the edge estimate. When $\rho_0<-1$, the routing score must be below $\tau$, so we incorporate the edge estimate directly. When $\rho_0\in[-1,1]$, an edge estimate can exceed $\tau$ even when
the true routing score is at most $\tau$. CoSearch therefore allows a margin
above $\tau$ before discarding the estimate. We obtain this margin from a
table $Q_\epsilon(\rho_0,\widehat A_C)$ prepared offline. Here
$\widehat A_C$ is the stored approximation of the reconstruction alignment
$A_C$ defined in Section~\ref{sec:codebook}. The parameter
$0<\epsilon<1$ specifies the allowed fraction of calibration samples whose
edge estimates exceed $\tau$ plus this margin. We divide the positive
excess above $\tau$ by $h_{e,u}$, giving
$\max\{0,(\est_{e,u}-\tau)/h_{e,u}\}$.
Each table entry stores a squared margin calibrated from this normalized
excess. Multiplying its square root by $h_{e,u}$ gives the allowed amount
above $\tau$ for the current vectors. We discard
the incoming edge estimate under the following condition.
\begin{equation}
 \est_{e,u}>\tau+
 h_{e,u}\sqrt{Q_\epsilon(\rho_0,\widehat A_C)}.
 \label{eq:edge-screen}
\end{equation}

To determine these margins, we generate unit query and edge vectors with
known cosines and encode the edge vectors using the selected codebooks and scalar
precision. For these unit vectors, the normalized excess is
$\max\{0,\rho_0-\mathcal K_g(\vq,\mathbf e_{u,x})\}$.
The table divides $\rho_0$ and the stored alignment into intervals.
Within each pair of intervals, we sample threshold values and true cosines
at least as large as each threshold. For each sampled threshold and true
cosine, we compute the empirical $1-\epsilon$ quantile of this excess
among samples in the alignment interval. The largest of these quantiles
is squared and stored in the table. During search, we use the entry for
the intervals containing $\rho_0$ and $\widehat A_C$. An edge estimate
discarded by this test leaves the candidate's accumulated estimates
unchanged. Notably, estimates from other parents can still contribute later.

Each edge estimate retained by screening contributes to the candidate's
fused score using the weights from Section~\ref{sec:distance-estimates}.
Write $\omega_p$ and $\omega_{e,u}$ for the weights of the point estimate
and the edge estimate from parent $\vu$, respectively.
For candidate $\vx$, let $P_x$ denote the sum of the incorporated weights
and let $S_x$ denote the sum of the estimates multiplied by their weights.
When its candidate state is first created, we initialize $S_x=P_x=0$.
We also initialize its edge-estimate count to zero and stop accepting
further edge estimates once this count reaches a fixed cap.
If a point code is stored for $\vx$, we compute its point estimate once
and initialize $S_x=\omega_p\est_p$ and $P_x=\omega_p$.
Each retained edge estimate updates the sums as follows.
\begin{equation}
 P_x\gets P_x+\omega_{e,u}
 \quad\text{and}\quad
 S_x\gets S_x+\omega_{e,u}\est_{e,u}.
 \label{eq:accumulator}
\end{equation}
After each update, we define the candidate's fused score as
$\widehat\delta_x=S_x/P_x$. The point estimate contributes once, while
later parents can contribute further edge estimates through the same
update until the cap is reached. Algorithm~\ref{alg:update} summarizes this screening and fusion.

\begin{algorithm}[!t]
\small
\LinesNumbered
\SetArgSty{text}
\caption{UpdateCandidate$(\vq,\vu,\vx,\tau)$}
\label{alg:update}
\KwIn{Query $\vq$, read parent $\vu$, candidate $\vx$, and boundary $\tau$}
\KwOut{Whether the edge estimate was incorporated}
\lIf{$\vx$ has a state whose edge estimate count has reached the cap}{\KwRet{false}}
Compute $(\est_{e,u},\omega_{e,u})$ by
\eqref{eq:edge-estimator} and \eqref{eq:plugin}\;
Screen the estimate as in Section~\ref{sec:candidate-state}\;
\lIf{the estimate is discarded}{\KwRet{false}}
\If{$\vx$ has no candidate state}{
  $S_x\gets0$, $P_x\gets0$\;
  Initialize its edge-estimate count to zero\;
  \If{a point code is stored for $\vx$}{
    Compute $(\est_p,\omega_p)$ by
    \eqref{eq:point-estimator} and \eqref{eq:plugin}\;
    $S_x\gets\omega_p\est_p$, $P_x\gets\omega_p$\;
  }
}
$S_x\gets S_x+\omega_{e,u}\est_{e,u}$\;
$P_x\gets P_x+\omega_{e,u}$\;
Increment the edge-estimate count of $\vx$\;
$\widehat\delta_x\gets S_x/P_x$\;
\KwRet{true}\;
\end{algorithm}

\section{Algorithms and Complexity Analysis}
\label{sec:index}

Section~\ref{sec:system} specifies the point and edge estimates and how
they contribute to a fused score. We now give the complete algorithms
that generate these codes on a given graph and use them during search.
We then analyze their storage and computational costs.

\subsection{Index Construction}
\label{sec:construction}

Given the dataset $X$, an existing graph $G=(X,E)$, and nonnegative
budgets $b_p,b_e$ with at least one positive, construction generates
the codes needed by Section~\ref{sec:distance-estimates}. We first
select the block partitions and shared codebooks as described in
Section~\ref{sec:codebook}. For point and edge coding, we use the
fixed orthogonal transforms $H_p$ and $H_e$ introduced in
Section~\ref{sec:distance-estimates}. We then calibrate the moments
of the selected representations using uniform unit directions as
described in Section~\ref{sec:codebook}. When $b_e>0$, we also prepare
the edge screening table $Q_\epsilon$ as described in
Section~\ref{sec:candidate-state}.

With these choices fixed, we generate one point code for each $\vx\in X$
when $b_p>0$. The encoded vector is $\vx$ for the variable-norm rule and
$\vr_o$ for the equal-norm rule, as specified in
Section~\ref{sec:distance-estimates}. Its transformed unit direction is
partitioned into blocks, and Equation~\eqref{eq:shared-codebook-assignment}
selects the codeword index stored for each block. The point table associates
these indices with the vector norm and scalar values required by
Equations~\eqref{eq:point-estimator} and~\eqref{eq:plugin}.

The same assignment procedure generates the edge codes. For each
$(\vu,\vx)\in E$, we encode the direction of
$\mathbf e_{u,x}=\vx-\vu$ using $H_e$ and the equal-norm rule.
The edge payload stores the selected indices, the edge norm, and
$\widehat A_C$, together with $\delta_0(\vx)$ for $\ell_2$ search.
These values evaluate the edge estimate, its weight, and the screening
test from Section~\ref{sec:system}. Each payload is attached to the corresponding
neighbor ID in the SSD node record of $\vu$. The point table and SSD node
records therefore implement the estimates of
Section~\ref{sec:distance-estimates} while preserving $G$. An entry graph
over sampled points supplies the entry nodes. Algorithm~\ref{alg:construction}
summarizes construction for the requested point and edge codes.
In point mode, the same algorithm skips edge
encoding and $Q_\epsilon$ calibration and stores only vectors and
neighbor IDs in the SSD node records.

\begin{algorithm}[!t]
\small
\LinesNumbered
\SetArgSty{text}
\caption{CoSearch index construction}
\label{alg:construction}
\KwIn{Dataset $X$ and existing graph $G=(X,E)$\newline
Budgets $b_p,b_e\ge0$ with at least one positive\newline
Candidate codebooks from Section~\ref{sec:codebook}}
\KwOut{Point table and SSD node records\newline
Entry graph and calibrated tables}
Select block partitions and final codebooks as in Section~\ref{sec:codebook}\;
Fix $H_p,H_e$ and calibrate the decoded moments\;
\If{$b_e>0$}{
  Prepare $Q_\epsilon$ as in Section~\ref{sec:candidate-state}\;
}
\ForEach{point $\vx\in X$}{
  \If{$b_p>0$}{
    Encode $\vx$ or $\vr_o$ using \eqref{eq:shared-codebook-assignment}\;
    Store its point code and scalar values in the point table\;
  }
}
\ForEach{parent $\vu\in X$}{
  Create the SSD node record for $\vu$\;
  Store its vector and outgoing neighbor IDs\;
  \If{$b_e>0$}{
    \ForEach{outgoing neighbor $\vx$ of $\vu$}{
      Encode $\mathbf e_{u,x}$ using \eqref{eq:shared-codebook-assignment}\;
      Store the edge code and scalar values beside the ID of $\vx$\;
    }
  }
}
Build the entry graph that supplies entry nodes\;
\KwRet{the completed index}\;
\end{algorithm}

\subsection{Search Procedure}
\label{sec:search}

We are now ready to describe the complete search procedure of CoSearch
using the fused scores from Section~\ref{sec:candidate-state}.
The frontier capacity $F\ge k$ controls the search breadth, and we use
$W$ to denote the maximum number of concurrent SSD reads.
The query first prepares lookup tables for the point and edge codes, then
searches the entry graph to obtain entry nodes. For each entry
node $\vx$, we initialize its frontier score and the sums $S_x,P_x$.
If a point code is stored, the initial score is $\est_p$, with
$S_x=\omega_p\est_p$ and $P_x=\omega_p$.
Otherwise, we set $S_x=P_x=0$ and initialize its frontier score with the
routing score computed from its vector stored in the entry graph. This
initial score is replaced by $S_x/P_x$ when the first edge estimate is
incorporated before read submission.
Using these initial scores, we insert the entry nodes into the
frontier. As candidates are expanded, we compute their routing scores
from the vectors read from SSD and retain the $k$ candidates with
the smallest scores in a separate result set.

With the initial candidates in place, CoSearch uses later edge estimates
to revise the order of future reads. Each edge estimate incorporated by
Algorithm~\ref{alg:update} updates the candidate's score and its position
in the frontier. A candidate outside the frontier is inserted when there
is room or its score is smaller than the largest frontier score. Insertion
into a full frontier removes the candidate with the largest score.
When a candidate is removed before read submission, its accumulated
estimates remain available. A later edge estimate can therefore improve
its score and return it to the frontier. Refinement ends when its SSD read
is submitted, fixing its score. Each candidate is submitted at most once.

These updated scores determine which candidates are read and expanded next.
CoSearch submits candidates in frontier order, allowing up to $W$
concurrent reads. When reads complete, it selects the first unexpanded
candidate in frontier order whose SSD node record has arrived. If no such
candidate is available, it waits for a read to complete and checks again.
Expanding a candidate $\vu$ computes its stored vector score, updates the
result set, and marks $\vu$ as expanded. Its frontier entry remains until
displaced by a better candidate. Each outgoing neighbor whose read has not
been submitted is then passed to Algorithm~\ref{alg:update}, and the frontier
is updated using the resulting score. Following PipeANN~\cite{pipeann},
SSD reads overlap with processing returned SSD node records, and the number
of concurrent reads can increase up to $W$ during traversal.

As traversal proceeds, CoSearch releases the buffers of removed candidates
whose SSD node records have arrived. A read already in progress completes,
but its returned SSD node record is discarded if the candidate has left the
frontier. The parent's buffer is released after its neighbors have been
processed. CoSearch stops when the frontier contains no unexpanded
candidate. It then finishes outstanding reads and returns the IDs of the
$k$ best candidates.
Algorithm~\ref{alg:query} summarizes the procedure.

\begin{algorithm}[!t]
\small
\LinesNumbered
\SetArgSty{text}
\caption{CoSearch$(\vq,k,F,W)$}
\label{alg:query}
\KwIn{Index, query $\vq$, and result count $k$\newline
Frontier capacity $F\ge k$ and maximum concurrent reads $W$}
\KwOut{The $k$ selected point IDs}
Prepare lookup tables and search the entry graph\;
Initialize entry candidate states and scores as described above\;
Initialize the frontier and result set\;
\While{the frontier contains an unexpanded candidate}{
  Submit frontier candidates with no read request, allowing up to $W$ concurrent reads\;
  Collect completed SSD reads\;
  \If{no unexpanded frontier candidate has been read}{
    Wait for a read to complete\;
    \textbf{continue}\;
  }
  Select the first unexpanded frontier candidate $\vu$ whose SSD node record has arrived\;
  Score $\vu$ using its stored vector\;
  Update the result set and mark $\vu$ as expanded\;
  \ForEach{neighbor $\vx$ of $\vu$ with no submitted read}{
    Refresh $\tau$ from the frontier\;
    \If{\textnormal{UpdateCandidate}$(\vq,\vu,\vx,\tau)=\textnormal{false}$}{
      \textbf{continue}\;
    }
    Update or insert $\vx$, keeping the $F$ smallest frontier scores\;
  }
  Release the parent's buffer\;
}
Finish outstanding reads\;
\KwRet{point IDs from the result set}\;
\end{algorithm}

\subsection{Space and Time Complexity}
\label{sec:cost}

We analyze the space and computation required by the preceding
algorithms. The point table occupies $Nb_p$ bytes of memory.
Additional memory is used by the entry graph, shared tables, resident ID
mapping and index loading structures, and workspaces of concurrent queries.
The mapping and loading structures include memory proportional to $N$.
Setting $b_p=0$ removes the point table. On SSD, the stored vectors and
neighbor IDs require $O(Nd+|E|)$ space at fixed precision, and
edge payloads add $|E|(b_e+b_s)$ bytes.

Constructing this index requires encoding the requested points and
edges of the given graph. Direct comparison against $J$ codewords
in each block costs $O(Jd)$ per encoded vector. After preparing
the transforms, the total code assignment cost is therefore
$O((N+|E|)Jd)$, in addition to writing the index. Codebook generation
and moment calibration are reusable offline computations.

During search, the query transforms and lookup tables are prepared
once. Each point or edge estimate takes time linear in the number
of its code blocks, and incorporating an estimate into fusion takes
$O(1)$ time. Scoring a stored vector takes $O(d)$ time, while an
insertion or score update in the ordered frontier takes at most
$O(F)$ time. The total query work therefore depends on the points
and edges examined during traversal. The I/O cost depends on the
number and sizes of the SSD node records read, with each candidate
read at most once.

\section{Experiments}
\label{sec:experiments}

We use a server with two Intel Xeon Platinum 8276L processors
(56 physical cores and 112 hardware threads), 754\,GiB of DRAM,
an 8\,TB GM9000 NVMe SSD, and Ubuntu 22.04.5. We build indexes with
multiple threads and, following the single-query setting of
ANN-Benchmarks~\cite{annbenchmarks}, run all searches with one query
thread. Every method has a 64\,GiB peak search memory limit.
We evaluate normalized cosine search on all four datasets.

\subsection{Experimental Setup}


Table~\ref{tab:datasets} summarizes our four evaluation datasets.
We compare with DiskANN, PipeANN, Starling, AlayaLaser, and
RaBitQ-SSD~\cite{diskann,pipeann,starling,laser,rabitqssd}. All SSD-resident base graphs use maximum out-degree 64 and construction list size 200. Other settings follow the papers or released implementations. The details are as follows.

\noindent\hangindent=1.25em\hangafter=1
\makebox[1.25em][l]{\textbullet}\textbf{DiskANN.}
We use PQ and native disk search with beam width 8 and no node cache.
\par

\noindent\hangindent=1.25em\hangafter=1
\makebox[1.25em][l]{\textbullet}\textbf{PipeANN.}
We use PQ and pipelined search. Its sampled entry graph uses a 1\% sample,
maximum out-degree 32, construction list size 64, $\alpha=1.2$,
and search list size 10. Beam width is 32, except 8 on Turing1B.
\par

\noindent\hangindent=1.25em\hangafter=1
\makebox[1.25em][l]{\textbullet}\textbf{Starling.}
We report Starling on MS MARCO and DataCompDR because constructing its two
1B indexes exceeds the available memory. On the high-dimensional datasets,
we use 128-byte PQ and an 8-KiB page so that each node fits in one page.
\par

\noindent\hangindent=1.25em\hangafter=1
\makebox[1.25em][l]{\textbullet}\textbf{AlayaLaser.}
We use PCA256 with 500 candidate entry points. Its code requires at
least 128 dimensions, excluding DEEP1B and Turing1B, and its configuration
is fixed across the high-dimensional code-budget groups.
\par

\noindent\hangindent=1.25em\hangafter=1
\makebox[1.25em][l]{\textbullet}\textbf{RaBitQ-SSD.}
We use 16-byte binary prefixes on DEEP1B and Turing1B and 64- and
128-byte prefixes on MS MARCO and DataCompDR, plus 12 bytes of scoring
factors and separate 4-byte IDs. We show the low-dimensional 16-byte
prefixes in the corresponding 16-byte group.
\par

\noindent\hangindent=1.25em\hangafter=1
\makebox[1.25em][l]{\textbullet}\textbf{DiskANN/PipeANN + CoSearch.}
Conversion preserves each source graph's adjacency, neighbor order,
and external IDs. Both converted indexes use CoSearch, so each comparison
with its source baseline fixes topology. Following PipeANN, CoSearch
overlaps computation with up to $W=32$ SSD reads per query.
Fusion and multi-parent updates are enabled, with at most three edge estimates per candidate. The entry graph uses
10,000 points, maximum out-degree 64, construction list size 128,
and $\alpha=1.2$. Edge-screening confidence is $1-\epsilon=0.95$.
\par

\noindent\textbf{Code budgets and measurement protocol.} We report query throughput in queries per second (QPS), random I/Os per query, and peak search resident set size (RSS). Random I/Os count transitions between noncontiguous read ranges submitted
by a query. The resident point-code budget $b_p$ includes auxiliary scalars and matches the DiskANN/PipeANN PQ bytes per vector. We test
$b_p\in\{16,32\}$ on DEEP1B and Turing1B and $b_p\in\{32,64,128\}$ on MS MARCO and DataCompDR. Unless otherwise specified, CoSearch uses fused mode and an edge-code budget $b_e$ of 16 bytes on DEEP1B, 16 bytes on Turing1B, 64 bytes on MS MARCO, and 96 bytes on DataCompDR. When edge estimates are enabled, CoSearch stores SSD-resident vector coordinates in INT16 together with the corresponding edge codes. After including the edge codes and 4-KiB alignment, the resulting records occupy at least as many 4-KiB blocks per node as the corresponding DiskANN or PipeANN records on all four datasets. Each configuration is warmed up before measurement.


\begin{table}[!t]
  \centering
  \caption{Dataset statistics.}
  \label{tab:datasets}
  \small
  \setlength{\tabcolsep}{4pt}
  \begin{tabular}{lrrrr}
    \toprule
    Dataset & \#Vectors & $d$ & \#Queries & Size (GiB) \\
    \midrule
    DEEP1B & 1B & 96 & 10,000 & 357.6 \\
    Turing1B & 1B & 100 & 1,000 & 372.5 \\
    MS MARCO & 113.5M & 1024 & 1,677 & 433.0 \\
    DataCompDR & 100M & 1536 & 10,000 & 572.2 \\
    \bottomrule
  \end{tabular}
\end{table}


\subsection{Estimator Accuracy and Fusion}
\label{sec:estimator-accuracy}

We compare with ExRaBitQ~\cite{exrabitq}, EDEN~\cite{eden},
BlockQuant~\cite{blockquant}, and TurboQuant~\cite{turboquant}.
Comparisons use matched total bytes per vector, including scalar
values. In Table~\ref{tab:estimator-accuracy}, bits/dim counts code bits
only, whereas $b_p$ includes the scalar. We compute the mean of the
dataset vectors and subtract it from the data vectors before encoding.
We restore each query's inner product with this mean when evaluating the
estimates and measure root mean squared error (RMSE) against cosine distances between the original
data vectors and queries.
We report mean RMSE over five trials. Full-dimensional encoders share
the primary random orthogonal transform in each trial. We evaluate EDEN with coordinate
subsampling before and after this transform. The latter uses an independent
mask and a lower-dimensional random orthogonal transform.
TurboQuant uses an additional independent Gaussian residual sketch.
We use the official ExRaBitQ implementation and the official
EDEN scalar quantizer, with EDEN adjusted to each byte budget. We implement
BlockQuant and TurboQuant following their papers. Table~\ref{tab:estimator-accuracy}
isolates estimator accuracy under this common centered protocol. The search
experiments instead use the point estimators in Section~\ref{sec:distance-estimates},
including their runtime treatment of the dataset mean.

\begin{table}[!t]
  \centering
  \caption{Mean RMSE reduction (\%) of point estimates relative to the most
  accurate evaluated estimator under the same total byte budget. Random
  uses random query--data pairs. Top-10 and Top-100 use the corresponding
  exact nearest neighbors. Positive values favor CoSearch. Bits/dim counts
  code bits per coordinate.}
  \label{tab:estimator-accuracy}
  \small
  \setlength{\tabcolsep}{2.5pt}
  \begin{tabular*}{\columnwidth}{@{\extracolsep{\fill}}lrrrrr@{}}
    \toprule
    Dataset & $b_p$ (B) & bits/dim & Random & Top-10 & Top-100 \\
    \midrule
    DEEP1B & 16 & 1.00 & +8.8 & +6.4 & +5.9 \\
    DEEP1B & 28 & 2.00 & +2.5 & +1.3 & +1.2 \\
    DEEP1B & 32 & 2.33 & $-$2.8 & $-$3.3 & $-$3.3 \\
    \midrule
    Turing1B & 11 & 0.56 & +19.4 & +22.6 & +24.0 \\
    Turing1B & 16 & 0.96 & +11.1 & +11.5 & +11.9 \\
    Turing1B & 17 & 1.04 & +10.8 & +10.0 & +10.3 \\
    Turing1B & 29 & 2.00 & +5.6 & +5.0 & +5.2 \\
    Turing1B & 32 & 2.24 & +12.0 & +12.1 & +11.7 \\
    Turing1B & 33 & 2.32 & +12.8 & +12.8 & +12.6 \\
    \midrule
    MS MARCO & 32 & 0.22 & +20.4 & +26.2 & +24.4 \\
    MS MARCO & 64 & 0.47 & +18.3 & +25.2 & +22.5 \\
    MS MARCO & 68 & 0.50 & +19.8 & +14.5 & +16.3 \\
    MS MARCO & 128 & 0.97 & +10.6 & +11.2 & +10.7 \\
    MS MARCO & 132 & 1.00 & +9.6 & +8.5 & +9.4 \\
    \midrule
    DataCompDR & 32 & 0.15 & +21.0 & +26.4 & +25.0 \\
    DataCompDR & 64 & 0.31 & +20.0 & +25.0 & +24.2 \\
    DataCompDR & 68 & 0.33 & +19.7 & +14.9 & +16.5 \\
    DataCompDR & 100 & 0.50 & +19.2 & +15.1 & +16.2 \\
    DataCompDR & 128 & 0.65 & +18.6 & +22.3 & +21.3 \\
    DataCompDR & 196 & 1.00 & +8.3 & +7.8 & +7.6 \\
    \bottomrule
  \end{tabular*}
\end{table}

\begin{table}[!t]
  \centering
  \caption{Fusion RMSE ($\times 10^2$) on exact ranks 1--100 with eight
  available graph parents. $\mathrm E_m$ combines $m$ edge estimates.
  $\mathrm{P{+}E}_m$ additionally includes one point estimate.}
  \label{tab:fusion-accuracy}
  \small
  \setlength{\tabcolsep}{1.5pt}
  \begin{tabular*}{\columnwidth}{@{\extracolsep{\fill}}lrrrrrrrr@{}}
    \toprule
    & & \multicolumn{7}{c}{RMSE ($\times 10^2$)} \\
    \cmidrule(l){3-9}
    Dataset & $b_p$ (B) & Point & $\mathrm E_1$ & $\mathrm{P{+}E}_1$ & $\mathrm{P{+}E}_2$ & $\mathrm{P{+}E}_4$ & $\mathrm{P{+}E}_8$ & $\mathrm E_8$ \\
    \midrule
    DEEP1B & 16 & 3.84 & 2.66 & 2.18 & 1.71 & 1.32 & \textbf{1.03} & 1.07 \\
    DEEP1B & 32 & 1.47 & 2.66 & 1.27 & 1.15 & 1.00 & \textbf{0.86} & 1.07 \\
    Turing1B & 16 & 4.58 & 4.06 & 3.04 & 2.54 & 2.11 & \textbf{1.81} & 1.93 \\
    Turing1B & 32 & 1.92 & 4.06 & 1.72 & 1.61 & 1.50 & \textbf{1.42} & 1.93 \\
    MS MARCO & 32 & 5.31 & 2.65 & 2.38 & 1.84 & 1.47 & \textbf{1.23} & 1.25 \\
    MS MARCO & 128 & 1.82 & 2.65 & 1.50 & 1.33 & 1.18 & \textbf{1.06} & 1.25 \\
    DataCompDR & 32 & 3.44 & 2.31 & 1.94 & 1.70 & 1.54 & \textbf{1.45} & 1.49 \\
    DataCompDR & 64 & 2.14 & 2.31 & 1.59 & 1.51 & 1.44 & \textbf{1.40} & 1.49 \\
    DataCompDR & 128 & 1.25 & 2.31 & \textbf{1.13} & 1.15 & 1.21 & 1.26 & 1.49 \\
    \bottomrule
  \end{tabular*}
\end{table}

\begin{figure*}[!t]
  \centering
  \includegraphics[width=\textwidth,height=0.82\textheight,keepaspectratio]{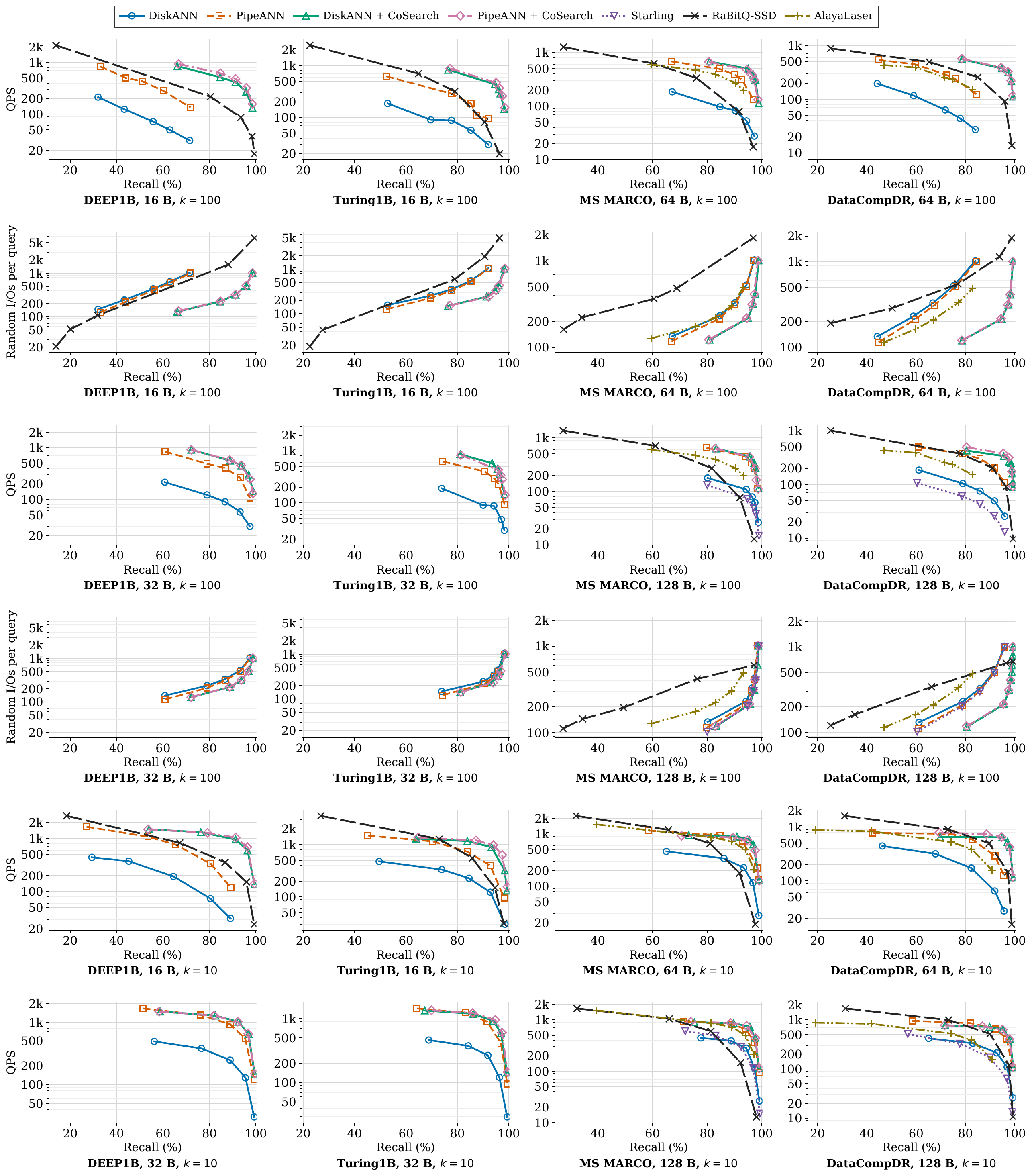}
  \caption{Search performance. $B$ denotes the resident point-code length and the binary-prefix length for RaBitQ-SSD.}
  \label{fig:end-to-end-performance}
  \Description{Twenty-four panels compare QPS and random I/Os against recall.
  The first two rows use smaller resident codes and k equal
  to 100, the middle two standard resident codes and k equal to 100, and the last two
  show QPS at k equal to 10 with smaller and standard resident codes. Starling is shown only at PQ128. AlayaLaser is a
  fixed PCA256 reference.}
\end{figure*}

\begin{figure*}[!t]
  \centering
  \includegraphics[width=\textwidth]{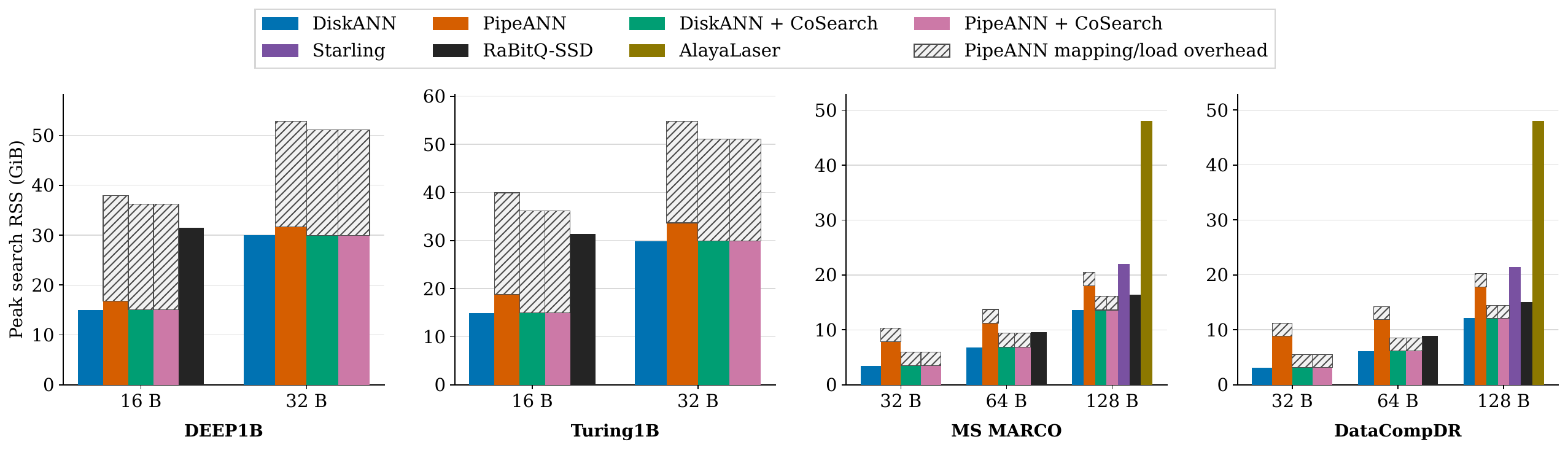}
  \caption{Peak search RSS for $k=100$.
  Starling uses PQ128. AlayaLaser uses PCA256 and is shown in
  the 128-byte groups. RaBitQ-SSD uses 16-, 64-, and 128-byte prefixes in the
  corresponding groups. Hatching marks
  PipeANN mapping and loading overhead. CoSearch uses the same PipeANN-derived
  search runtime, so its bars include this overhead.}
  \label{fig:search-peak-rss}
  \Description{Measured peak search RSS at k equal to 100 across four datasets and resident-code budgets. Starling uses PQ128 on MS MARCO and DataCompDR. AlayaLaser's PCA256 measurements are displayed in the 128-byte groups without changing its configuration. RaBitQ-SSD uses 16-byte prefixes on DEEP1B and Turing1B and 64- and 128-byte prefixes on MS MARCO and DataCompDR, displayed in the corresponding groups. Its 12-byte scoring factors and separate 4-byte IDs are included in RSS. Hatched sections identify PipeANN mapping and loading overhead.}
\end{figure*}

\begin{figure*}[!t]
  \centering
  \includegraphics[width=\textwidth]{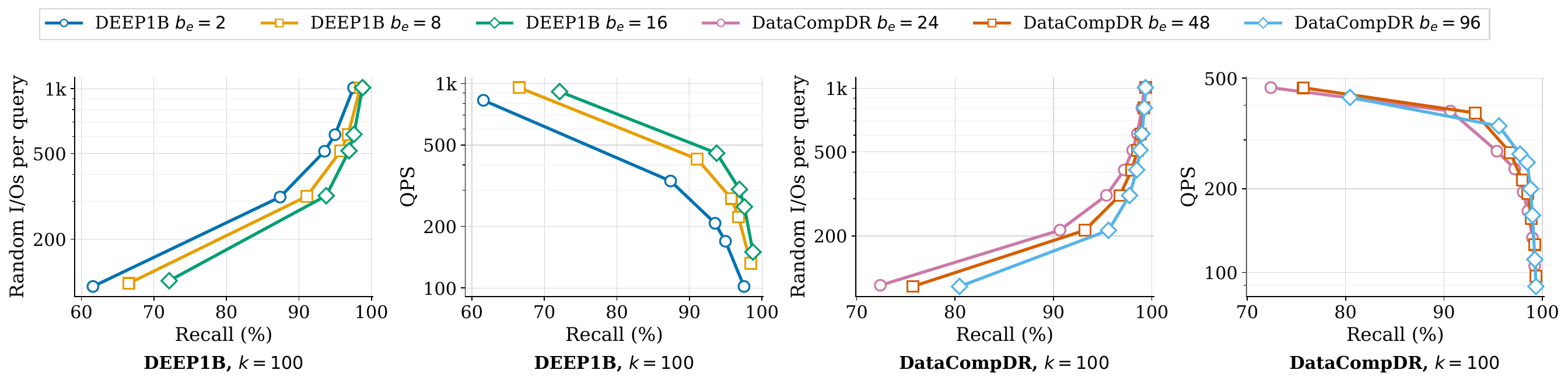}
  \caption{Edge-code budgets for $k=100$ on DiskANN
  graphs. Point codes use 32 bytes on DEEP1B and 128 bytes on DataCompDR.}
  \label{fig:edge-level-ablation}
  \Description{QPS and random I/Os against recall for different edge-code lengths on DEEP1B and DataCompDR, with fixed point codes and DiskANN source graphs.}
\end{figure*}

Table~\ref{tab:estimator-accuracy} compares our point estimates with the
evaluated baseline having the lowest RMSE for each dataset, budget, and pair group. CoSearch
achieves the lowest mean RMSE in 19 of the 20 settings across all three
groups of query--vector pairs. Reductions reach 15--26\% below 0.7 bit
per coordinate and 6--12\% near one bit. The largest gains therefore
occur at small byte budgets.

We next evaluate fusion using the point and edge estimates defined in
Section~\ref{sec:distance-estimates}. Table~\ref{tab:fusion-accuracy} reports
their errors before edge screening. For each query, we use candidates among
the exact 100 nearest neighbors that have at least eight parents in the graph.
We select eight parents for each candidate using a fixed hash of their IDs.
Here $\mathrm E_m$ combines $m$ edge estimates, and
$\mathrm{P{+}E}_m$ adds one point estimate
using inverse variance weights.
On DEEP1B at 32 bytes, one parent lowers RMSE by 13.6\% relative
to the point estimate and eight lower it by 41.5\%. Using eight parents
reduces RMSE by 26.0\% on Turing1B at 32 bytes and 41.8\% on MS MARCO
at 128 bytes. These results show that edge estimates can provide complementary
information to point estimates.

\subsection{Search under Resident-Code Budgets}
\label{sec:end-to-end}

Figure~\ref{fig:end-to-end-performance} compares search under smaller and
standard resident-code budgets. Comparisons between CoSearch and its corresponding
DiskANN or PipeANN baseline use the same source graph and resident point-code budget. At the standard matched point-code budgets of 32 bytes on DEEP1B and
Turing1B and 128 bytes on MS MARCO and DataCompDR, CoSearch reduces
random I/Os by 15--74\% relative to PipeANN at 95\% recall for $k=100$.
For $k=10$ at 98\% recall, it provides 34--56\% higher QPS. The curves also
compare CoSearch with DiskANN, Starling, AlayaLaser, and RaBitQ-SSD.

Table~\ref{tab:no-point-codes} reports edge mode, which uses no point
codes in memory. At 95\% recall for $k=100$, CoSearch delivers about
twice PipeANN's geometric-mean QPS while reducing peak search RSS by 60--88\%.
Adding the standard matched point codes reduces random I/Os by 19--26\%
relative to edge mode across all four datasets.

Figure~\ref{fig:search-peak-rss} further shows the memory tradeoff from
shorter point codes. Reducing the point-code budget from 32 to 16 bytes on
DEEP1B and Turing1B and from 128 to 32 bytes on MS MARCO and DataCompDR
reduces CoSearch peak search RSS from 51.1 to 36.2\,GiB, 51.0 to 36.1\,GiB,
16.1 to 6.0\,GiB, and 14.5 to 5.5\,GiB, respectively.
On MS MARCO and DataCompDR, Starling with PQ128 uses 21.5--22.0\,GiB,
and AlayaLaser uses about 48\,GiB.
Tables~\ref{tab:index-construction-time} and~\ref{tab:ssd-index-size}
report the indexes' conversion cost and SSD footprint.

\begin{table}[!t]
  \centering
  \caption{Graph build and CoSearch conversion time in hours for the DiskANN
  and PipeANN source-index paths.}
  \label{tab:index-construction-time}
  \small
  \setlength{\tabcolsep}{3.5pt}
  \begin{tabular*}{\columnwidth}{@{\extracolsep{\fill}}lrrrr@{}}
    \toprule
    & \multicolumn{2}{c}{DiskANN path} & \multicolumn{2}{c}{PipeANN path} \\
    \cmidrule(lr){2-3}\cmidrule(lr){4-5}
    Dataset & Build & Convert & Build & Convert \\
    \midrule
    DEEP1B     & 22.65 & 11.09 & 39.53 & 11.21 \\
    Turing1B   & 26.28 & 13.46 & 35.88 & 15.09 \\
    MS MARCO   & 12.55 &  5.63 & 15.01 &  5.88 \\
    DataCompDR & 16.56 & 11.48 & 38.05 & 11.05 \\
    \bottomrule
  \end{tabular*}
\end{table}

\begin{table}[!t]
  \centering
  \caption{SSD index size (GiB).
  The edge-code budget is adjustable. Point mode adds no edge-code storage.}
  \label{tab:ssd-index-size}
  \small
  \setlength{\tabcolsep}{3.5pt}
  \begin{tabular*}{\linewidth}{@{\extracolsep{\fill}}lrrrrr@{}}
    \toprule
    & & \multicolumn{2}{c}{DiskANN path} & \multicolumn{2}{c}{PipeANN path} \\
    \cmidrule(lr){3-4}\cmidrule(lr){5-6}
    Dataset & $b_e$ (B) & DiskANN & CoSearch & PipeANN & CoSearch \\
    \midrule
    DEEP1B     & 16 & 665.6 & 1925.5 & 678.3 & 1918.7 \\
    Turing1B   & 16 & 699.1 & 1920.9 & 678.6 & 1914.8 \\
    MS MARCO   & 64 & 879.6 & 879.0 & 879.6 & 878.5 \\
    DataCompDR & 96 & 774.9 & 1107.8 & 774.9 & 1051.8 \\
    \bottomrule
  \end{tabular*}
\end{table}

\begin{table}[!t]
  \centering
  \caption{CoSearch edge mode on PipeANN graphs at 95\% recall for $k=100$.
  PipeANN uses its standard 32-byte PQ on DEEP1B and Turing1B and 128-byte PQ on MS MARCO and DataCompDR.
  Peak search RSS reports PipeANN/CoSearch in GiB, and QPS is relative to PipeANN.
  Random I/O reduction is measured after enabling the standard 32- or 128-byte point codes.}
  \label{tab:no-point-codes}
  \small
  \setlength{\tabcolsep}{2pt}
  \begin{tabular*}{\columnwidth}{@{\extracolsep{\fill}}lrrr@{}}
    \toprule
    Dataset & RSS & QPS / PipeANN & Random I/O reduction (\%) \\
    \midrule
    DEEP1B     & 52.88 / 21.25 & 2.16 & 24.1 \\
    Turing1B   & 54.84 / 21.24 & 1.89 & 26.2 \\
    MS MARCO   & 20.50 / 2.59  & 1.23 & 22.7 \\
    DataCompDR & 20.20 / 2.52  & 2.39 & 19.2 \\
    \bottomrule
  \end{tabular*}
\end{table}

\begin{figure*}[!t]
  \centering
  \includegraphics[width=\textwidth]{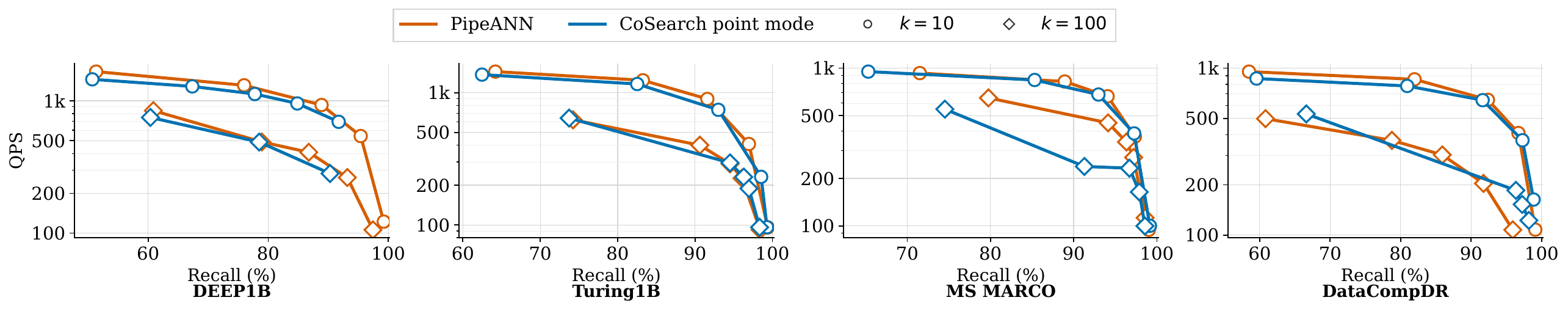}
  \caption{PQ vs. CoSearch point mode. Point codes use 32 bytes on DEEP1B
  and Turing1B and 128 bytes on MS MARCO and DataCompDR. CoSearch point mode
  uses data-independent codebooks and reads FP32 vectors from SSD.}
  \label{fig:point-mode}
  \Description{Four panels compare QPS against recall for native PipeANN PQ
  and CoSearch point mode at k equal to 10 and 100.}
\end{figure*}

\subsection{Ablation Studies}
\label{sec:ablations}

Figure~\ref{fig:edge-level-ablation} varies $b_e$ on DiskANN graphs
with fixed point codes and $k=100$. On DEEP1B at 95\%
recall, increasing $b_e$ from 2 to 8 improves QPS by 75\% and reduces
random I/Os by 24\%. At 16 bytes, the gains over 2 bytes reach 132\% and
39\%. On DataCompDR, moving from 24 to 48 bytes improves QPS by
14\% and reduces random I/Os by 13\%. At 96 bytes, these gains reach
21\% and 31\%, respectively. Larger edge-code budgets therefore improve read selection.

\begin{table}[!t]
  \centering
  \caption{SSD (GiB)--performance tradeoff at 95\% recall for $k=100$.
  CoSearch uses DiskANN source graphs.
  Best is the higher-QPS result of DiskANN and PipeANN.}
  \label{tab:edge-budget-tradeoff}
  \begin{tabular}{lrrrr}
    \toprule
    Dataset & $b_e$ (B) & Best SSD & CoSearch & QPS ratio \\
    \midrule
    DEEP1B & 8  & 678.3 & 1315.6 & $1.68\times$ \\
           & 16 & 678.3 & 1925.5 & $2.23\times$ \\
    DataCompDR & 48 & 774.9 & 772.4 & $2.48\times$ \\
               & 96 & 774.9 & 1107.8 & $2.63\times$ \\
    \bottomrule
  \end{tabular}
\end{table}

Table~\ref{tab:edge-budget-tradeoff} compares each CoSearch configuration with the best baseline. On DEEP1B, reducing $b_e$ from 16 to 8 bytes reduces the SSD index size by 31.7\% while retaining $1.68\times$ the best baseline's QPS. On DataCompDR, $b_e=48$ yields a slightly smaller SSD index than the best baseline and reaches $2.48\times$ its QPS. Figure~\ref{fig:point-mode} isolates the point estimator. CoSearch uses reusable codebooks generated independently of the indexed dataset while retaining the PipeANN graph, FP32 SSD vectors, and search
procedure. Without dataset-specific training, CoSearch point mode remains competitive with PipeANN's trained PQ in several operating ranges.

\section{Related Work}
\label{sec:related}

Graph-based ANNS organizes vectors in sparse proximity graphs and searches
by repeatedly expanding promising candidates~\cite{hnsw,nsg}. Recent
database research improves graph construction and
organization~\cite{cagra,tagore,fastkcna,optsng,vista,lsg}, accelerates
distance evaluation and adapts search to query
difficulty~\cite{lvq,finger,adsampling,symphonyqg,darth}, and addresses query
distribution shifts and dynamic
updates~\cite{roargraph,hardness,gti,wolverine}. Projection-based routing
also reduces unnecessary exact comparisons~\cite{pkf,peo,pag}.

In this paper, we focus on SSD-based graph search, where traversal must
account for the cost of reading records from storage.
DiskANN stores full vectors and graph records on SSD while retaining
compressed point codes in memory to guide traversal~\cite{diskann}.
FreshDiskANN extends this design to streaming workloads, supporting
concurrent insertions, deletions, and searches~\cite{freshdiskann}.
PipeANN overlaps computation and I/O through an asynchronous
pipeline, improving I/O utilization while retaining resident point codes
for routing~\cite{pipeann}. DiskANN++ and Starling shorten navigation
paths through query-sensitive entry selection and auxiliary memory graphs,
respectively, and improve disk locality through graph reordering and page
or block search~\cite{diskannpp,starling}. OctopusANN combines navigation,
layout, and scheduling optimizations~\cite{octopusann}. In these systems,
choosing the next records to read still relies on the available distance
estimates.

To reduce the memory required by routing codes, LM-DiskANN and AiSAQ store
neighbors' compressed codes with their parent records instead of retaining
the complete code array in memory~\cite{lm-diskann,aisaq}. LM-DiskANN
also supports dynamic maintenance, while AiSAQ studies rapid index
switching and billion-scale retrieval. Loading neighbor codes with a parent
allows search with little resident routing data, at the cost of additional
SSD space. This storage overhead depends on the graph degree and the
length of the duplicated codes. However, copies of a fixed candidate code
still describe the same vector in the same way. Encountering that code
through another parent therefore repeats the same estimate.

Other systems target computation and data movement costs.
AlayaLaser uses principal component analysis and vectorized neighbor
layouts to accelerate high-dimensional SSD search, with effectiveness
sensitive to query distribution shifts~\cite{laser}. Beyond CPU-only
execution, FusionANNS uses CPU/GPU cooperative filtering and reranking to
reduce data movement among CPUs, GPUs, and SSDs~\cite{fusionanns}.
FlashANNS overlaps GPU graph traversal and SSD accesses through a GPU-driven
asynchronous I/O pipeline~\cite{flashanns}. RaBitQ-SSD~\cite{rabitqssd} combines IVF-based candidate selection,
split RaBitQ codes, and pipelined I/O for SSD-resident vector search.
A configurable code prefix remains in memory and supports distance
estimation and candidate pruning.


\section{Conclusion}
\label{sec:conclusion}

We studied cooperative estimation for memory-efficient SSD graph search. To combine information from memory and SSD, we introduced CoEst to calibrate point and edge estimates and CoSearch to fuse them before issuing reads. This cooperation allows edge information to compensate for shorter or absent point codes, reducing the memory needed to guide search. Experiments on four large datasets show that CoSearch reduces random I/Os at matched standard point-code budgets and exceeds PipeANN's QPS with 60--88\% lower peak search RSS in edge mode.

\renewcommand{\acksname}{AI Declaration}
\begin{acks}
We used LLMs for writing and coding assistance. The authors reviewed the outputs and take full responsibility for the final work.
\end{acks}

\bibliographystyle{ACM-Reference-Format}
\bibliography{references}

\end{document}